\documentclass[aps,prb,bibliography,superscriptaddress,twocolumn]{revtex4-2}
\usepackage[utf8]{inputenc}
\usepackage{amsmath}
\usepackage{physics}
\usepackage{mathtools}
\usepackage{amsfonts}
\usepackage{amssymb}
\usepackage{graphicx}
\usepackage{subcaption}
\usepackage{textcomp}
\usepackage[dvipsnames]{xcolor}
\usepackage{mathrsfs}
\usepackage{makecell}
\usepackage{soul}
\usepackage{url}

\begin{document}
\title{Strain-induced Berry curvature dipole in few layers of two-dimensional polar metal PtBi$_2$}
\author{Amiya Mondal}
\email{amiyamondal@iisc.ac.in}
\affiliation{Solid State and Structural Chemistry Unit, Indian Institute of Science, Bangalore 560012, India}
\author{Awadhesh Narayan}
\email{awadhesh@iisc.ac.in}
\affiliation{Solid State and Structural Chemistry Unit, Indian Institute of Science, Bangalore 560012, India}
\date{\today}

\begin{abstract}
PtBi$_2$ is a recently predicted two-dimensional polar metal in which a spontaneous out-of-plane polarization coexists with metallicity. Using density functional theory combined with maximally localized Wannier functions, we investigate the Berry curvature dipole (BCD) and the resulting nonlinear Hall effect (NLHE) in monolayer, bilayer, and trilayer PtBi$_2$. Our symmetry analysis shows that the threefold rotational symmetry of the pristine crystal forces the BCD to vanish in all three thicknesses, and that a small uniaxial strain along either in-plane axis lowers the symmetry to a single mirror line, activating one nonzero component. This BCD component is markedly enhanced in the bilayer, with its largest peak increasing from about 0.4~\AA{} in the monolayer to 2.3~\AA{} in the bilayer, and it grows further to above 5~\AA{} in the trilayer. We attribute this growth to the larger number of bands and Berry curvature hot spots introduced by each additional layer. In all thicknesses, the sign of the BCD is tied to the direction of the polarization, so that the two degenerate polarization states yield nonlinear Hall currents of opposite sign. Our results identify few-layer PtBi$_2$ as a platform in which the nonlinear Hall response can be tuned continuously by strain and, if the polarization can be reversed, switched in a nonvolatile manner.
\end{abstract}
\maketitle

\section{Introduction}

Ferroelectrics, whose spontaneous electric polarization can be reversed by an external electric field, are central to many memory, sensing, and electromechanical technologies~\cite{lines1978principles,scott2007applications,martin2016thin}. Polarization and metallicity, however, are usually regarded as incompatible. Conduction electrons typically screen the long-range dipolar interactions that stabilize a polar distortion, and they also screen any applied field within a short distance of the surface. As a result, ferroelectric order is found almost exclusively in insulators. In 1965, Anderson and Blount nevertheless argued on symmetry grounds that this incompatibility is not fundamental~\cite{anderson1965symmetry}. A metal could, in principle, undergo a structural phase transition in which a polar axis develops and the inversion center is lost, much as in a conventional ferroelectric. Since the polarization of such a metal generally cannot be reversed by an external field, these materials are now referred to as polar metals rather than ferroelectric metals~\cite{kim2016polar,benedek2016ferroelectric,puggioni2015design,zhou2020review,bhowal2023polar,hickox2023polar,xiao2020electrical}. An unambiguous realization came nearly five decades later, when Shi \textit{et al.} observed a ferroelectric-like transition in metallic LiOsO$_3$ synthesized under high pressure~\cite{shi2013ferroelectric}. Since then, interest in polar metals has broadened considerably. Part of the motivation is that a polar crystal structure combined with a Fermi surface can give rise to electronic responses that are absent in both centrosymmetric metals and polar insulators~\cite{zhou2020review,bhowal2023polar,hickox2023polar}.

\begin{figure}[b]
\centering
\includegraphics[width=0.4\textwidth,height=0.4\textheight,keepaspectratio]{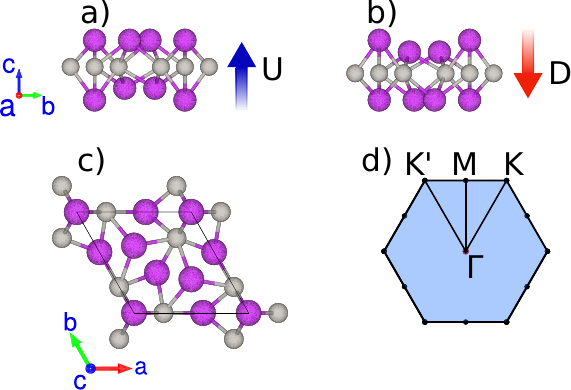}
\caption{Structure of monolayer PtBi$_2$ showing (a) the side view of the unit cell with up polarization (denoted as U), (b) the side view of the unit cell with down polarization (denoted as D), and (c) the top view. (d) Brillouin zone of the two-dimensional structure. In each layer, the Pt atoms are sandwiched between two Bi atomic layers. The purple and grey spheres represent Bi and Pt atoms, respectively.}
\label{struc}
\end{figure}

Layered PtBi$_2$ has recently emerged as a candidate polar metal in the two-dimensional limit. Its bulk trigonal phase crystallizes in the noncentrosymmetric space group $P31m$~\cite{xu2016synthesis} and is a van der Waals Weyl semimetal that has attracted considerable experimental attention. Photoemission measurements, supported by \textit{ab initio} calculations, have identified topological Fermi arcs on opposite surfaces of the crystal that become superconducting at low temperature while the bulk remains normal~\cite{kuibarov2024evidence}. Tunneling spectroscopy has confirmed this surface superconductivity up to about 5~K~\cite{schimmel2024surface}. Subsequent high-resolution photoemission has resolved nodes in the superconducting gap on the arcs, consistent with an unconventional $i$-wave pairing~\cite{changdar2025nodal}, and a robust surface superconducting state hosting a vortex lattice has also been reported~\cite{moreno2025robust}. At the monolayer limit, tunneling spectroscopy has visualized one-dimensional topological edge channels~\cite{nie2020robust}. On the theoretical side, first-principles calculations predict that PtBi$_2$ monolayer exfoliated from the bulk spontaneously breaks both inversion and out-of-plane mirror symmetry through a vertical displacement of its Bi atoms. This distortion produces an out-of-plane polarization that coexists with metallic conduction and a nontrivial $\mathbb{Z}_2$ band topology~\cite{yang2024twodimensional}. The two resulting polarization states, which we label U and D [Fig.~\ref{struc}(a) and (b)], are energetically degenerate and related to each other by inversion. The computed barrier between them is comparable to those of established two-dimensional ferroelectrics~\cite{yang2024twodimensional}. This suggests that the polarization may be reversible by an out-of-plane field, but such switching has not yet been demonstrated experimentally. We therefore refer to PtBi$_2$ as a polar metal throughout this work.

\begin{figure}[!t]
\centering
\includegraphics[width=\columnwidth,height=0.3\textheight,keepaspectratio]{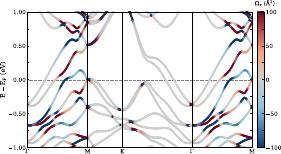}
\caption{Electronic band structure of D-stacked monolayer PtBi$_2$, showing a prominent Rashba splitting around the $\Gamma$ point. The color on the bands indicates the Berry curvature. The band structure of the U-stacked monolayer is identical, and the Berry curvature distribution is exactly opposite.}
\label{mono-bs}
\end{figure}

\begin{figure*}[t]
\centering
\includegraphics[width=0.95\textwidth,height=0.45\textheight,keepaspectratio]{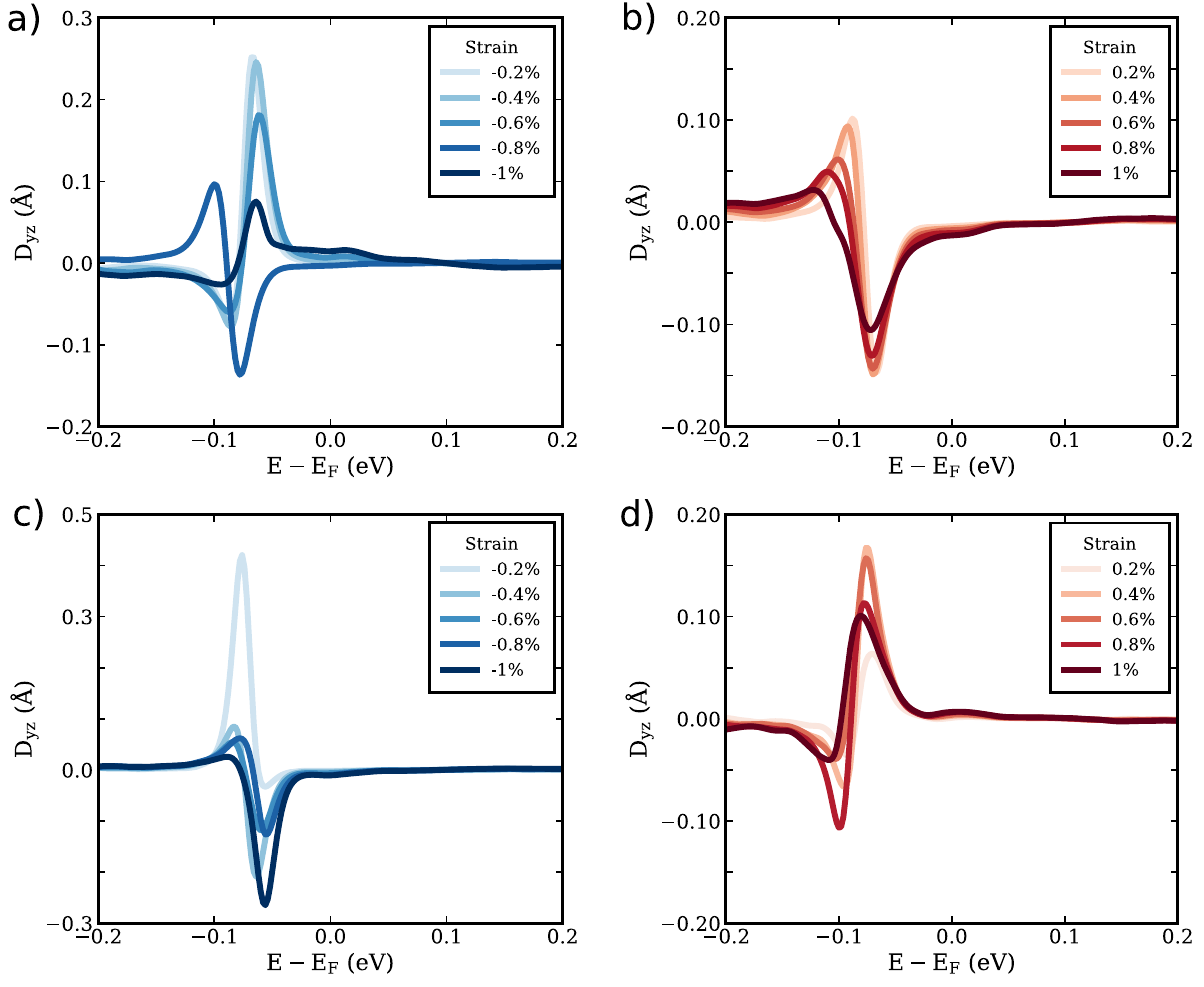}
\caption{Variation of the BCD with uniaxial strain in monolayer PtBi$_2$ with (a) compressive and (b) tensile strain along the $x$-axis and (c) compressive and (d) tensile strain along the $y$-axis. The BCD peaks lie just below the Fermi level and have magnitudes of the order of $10^{-1}$~\AA.}
\label{mono-uni}
\end{figure*}

Polar metals pose a practical difficulty: because free carriers screen external fields, their polarization cannot be read out with the polarization-field hysteresis measurements routinely used for insulating ferroelectrics. Therefore, other probes of the broken inversion symmetry are needed~\cite{zhou2020review}. Nonlinear transport offers such a probe. In a crystal without an inversion center, an ac driving current at frequency $\omega$ can generate a transverse voltage at $2\omega$ and at zero frequency, even in the absence of a magnetic field or magnetic order~\cite{du2021nonlinear,ortix2021nonlinear,bandyopadhyay2024non}. In the semiclassical description of Sodemann and Fu, this NLHE is controlled by the BCD, which measures the imbalance of Berry curvature between opposite sides of the Fermi surface~\cite{sodemann2015quantum}. Two properties of the BCD make it particularly well suited to polar metals. First, it is a Fermi-surface quantity, so metallicity, which hampers conventional ferroelectric characterization, becomes a prerequisite rather than an obstacle. Second, the BCD is odd under inversion, so two polarization states related by inversion must produce nonlinear Hall signals of opposite sign, providing an all-electrical readout of the polarization direction. In heavy-element compounds, spin-orbit coupling can further strengthen the response, because the Rashba-split bands and band crossings it creates near the Fermi level concentrate Berry curvature in momentum space~\cite{kumar2021room,singh2020engineering}.

A polar crystal structure alone, however, does not guarantee a finite BCD. In a two-dimensional crystal, only the out-of-plane Berry curvature $\Omega_z$ survives, so the BCD reduces to an in-plane pseudovector with components $D_{xz}$ and $D_{yz}$. Any rotation axis normal to the layer therefore forces it to vanish, and the highest symmetry compatible with a nonzero BCD is a single mirror line~\cite{sodemann2015quantum}. Monolayer PtBi$_2$ retains a threefold rotation axis together with three vertical mirror planes, so its BCD vanishes despite the polar distortion. Obtaining a finite BCD is thus a problem of reducing the symmetry further~\cite{joseph2024chirality}. Several routes to this have been explored. Uniaxial strain lowers the symmetry of transition metal dichalcogenides and produces a sizable BCD~\cite{you2018berry,son2019strain}. The stacking order and thickness of few-layer crystals provide another route~\cite{ma2019observation,kang2019nonlinear,joseph2021topological,bandyopadhyay2023berry,sharma2025large}. Out-of-plane electric fields offer a tunable alternative~\cite{zhang2018electrically,bandyopadhyay2022electrically,bhattacharya2025electric,mondal2026electric}, and pressure-driven topological transitions in BiTeI are predicted to yield a giant BCD~\cite{facio2018strongly}. For PtBi$_2$, uniaxial strain is a particularly natural choice. It removes the threefold axis while leaving the polar axis intact, so that strain controls whether a BCD appears and how large it is. The polarization, in turn, is expected to fix its sign. The up (U) and down (D) states [as presented in Fig.\ref{struc}(a) and (b)] are related by inversion, under which the BCD is odd, so their BCD values must be equal in magnitude and opposite in sign. In principle, this gives two independent handles on the nonlinear Hall response, one continuous (strain) and one discrete (polarization reversal).

The transport consequences of the polar metallic state of PtBi$_2$ have begun to receive theoretical attention. Semiclassical Boltzmann calculations for the monolayer have predicted an in-plane conductivity anisotropy that distinguishes competing high-temperature paraelectric phases, efficient charge-to-spin conversion through the Edelstein and spin Hall effects, and a strain-induced BCD~\cite{li2026electrical}. Independently, the Edelstein response of the monolayer has been shown to reverse sign with the polarization and to be tunable by biaxial strain~\cite{pan2026tunable}. In bilayers, the relative orientation of the two layer polarizations has been proposed as a route to multistate control of spin-charge conversion~\cite{pan2026multistate}. These studies have focused either on the monolayer or, for bilayers, on spin responses. How the BCD evolves as layers are added, and whether the additional bands and band crossings that accompany each new layer enhance it, has not yet been addressed. This question is directly relevant to experiment, since few-layer flakes are a natural target for exfoliation-based measurements.

In this work, we address this question using first-principles calculations combined with Wannier-based tight-binding models for monolayer, bilayer, and trilayer PtBi$_2$. We first establish from symmetry that the BCD vanishes in the pristine layered structures, and that a small uniaxial strain along either in-plane axis activates a single component, $D_{yz}$. We then show that the peak magnitude of $D_{yz}$ grows several-fold from the monolayer (up to $\sim 0.4$~\AA) to the bilayer (up to $\sim 2.3$~\AA), and we relate this enhancement to the larger number of Berry curvature hot spots near the Fermi level in the thicker structure. The enhancement continues beyond the bilayer, and for a DDD-stacked trilayer under 0.2\% uniaxial strain, the peak BCD exceeds 5~\AA, more than twice the largest bilayer value. Finally, we show that the BCD of the U and D polarization states is opposite in sign and equal in magnitude, consistent with their inversion relation, and that the same symmetry argument extends this sign reversal to the trilayer. Together, these results identify few-layer PtBi$_2$ as a polar metal in which strain and polarization provide complementary control over the nonlinear Hall response.

\begin{figure*}[t]
\centering
\includegraphics[width=0.85\textwidth,height=0.4\textheight,keepaspectratio]{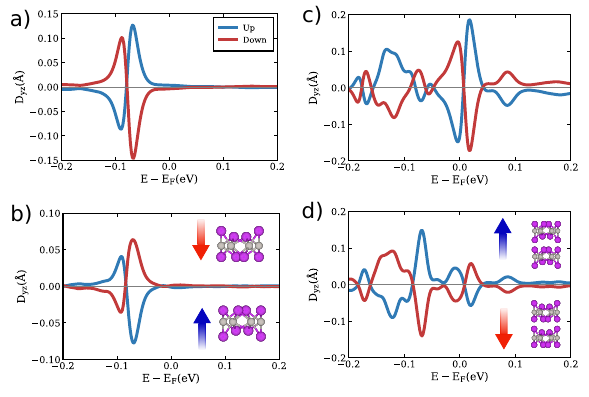}
\caption{Comparison of the BCD of U- and D-polarized structures under 0.2\% uniaxial strain with (a) strain along $x$ and (b) strain along $y$ in monolayer PtBi$_2$, (c) strain along $x$ and (d) strain along $y$ in bilayer PtBi$_2$. In all cases the two polarization states give BCD values of nearly equal magnitude and opposite sign.}
\label{u-d}
\end{figure*}

\section{Computational details}
 
We studied the monolayer in both polarization states (U and D), the DD-stacked bilayer (together with the UU-stacked bilayer for the comparison of the two polarization states), and the DDD-stacked trilayer. Each structure was modeled as a slab separated from its periodic images by at least 34~\AA{} of vacuum along $z$. Uniaxial compressive and tensile strains of magnitude up to 1\% were applied along $x$ and $y$. In every structure the atomic positions were relaxed until all force components were smaller than $10^{-5}$~eV/\AA.
 
Total energies and Kohn-Sham states were obtained with the {\sc quantum espresso} code~\cite{giannozzi2009quantum,giannozzi2017advanced}, using projector-augmented-wave potentials, the generalized gradient approximation of Perdew, Burke, and Ernzerhof~\cite{perdew1996generalized}, a 60~Ry kinetic-energy cutoff, and a $9 \times 9 \times 1$ $k$-point grid. Spin-orbit coupling was included in both the structural relaxations and the electronic structure calculations, since it is responsible for the substantial Rashba splitting of the Bi-derived bands.
 
The Berry curvature is sharply peaked near band crossings, so a converged BCD requires far denser momentum sampling than is practical in a direct first-principles calculation. We therefore constructed a tight-binding model from maximally localized Wannier functions~\cite{marzari1997maximally} of Pt $d$ and Bi $p$ character using {\sc wannier90}~\cite{mostofi2008wannier90}.
 
In a two-dimensional crystal only the out-of-plane Berry curvature is nonzero, and the BCD reduces to an in-plane pseudovector with components~\cite{sodemann2015quantum}
\begin{equation}
D_{az} = \sum_n \int [d\mathbf{k}] \, f_0(\varepsilon_{n\mathbf{k}}) \, \frac{\partial \Omega_{n}}{\partial k_a}
= -\hbar \sum_n \int [d\mathbf{k}] \, \frac{\partial f_0}{\partial \varepsilon} \, v_{n,a} \, \Omega_{n},
\label{eq:bcd}
\end{equation}
where $a = x, y$, $[d\mathbf{k}] = d^2k/(2\pi)^2$, $f_0$ is the Fermi-Dirac distribution, and $v_{n,a} = \hbar^{-1}\partial\varepsilon_{n\mathbf{k}}/\partial k_a$ is the band velocity. The Berry curvature of band $n$ is evaluated from the Wannier Hamiltonian $H(\mathbf{k})$ as~\cite{xiao2010berry}
\begin{equation}
\Omega_{n}(\mathbf{k}) = -2\,\mathrm{Im} \sum_{m \neq n} \frac{\langle n | \partial_{k_x} H | m \rangle \langle m | \partial_{k_y} H | n \rangle}{(\varepsilon_{n\mathbf{k}} - \varepsilon_{m\mathbf{k}})^2},
\label{eq:omega}
\end{equation}
whose energy denominator produces the hot spots at band crossings and near-degeneracies discussed in Sec.\ref{sec:mono}. Equations~\eqref{eq:bcd} and \eqref{eq:omega} were evaluated using the {\sc wannier-berri} code~\cite{tsirkin2021high}. 

\section{M\lowercase{onolayer} P\lowercase{t}B{\lowercase{i}}\textsubscript{2}}\label{sec:mono}

\subsection{General properties}

Bulk trigonal PtBi$_2$ (space group $P31m$, No.~157) is a layered van der Waals crystal with experimental lattice constants $a = b = 6.589$~\AA{} and $c = 6.077$~\AA~\cite{xu2016synthesis}. The weak interlayer bonding makes exfoliation of single layers plausible~\cite{yang2024twodimensional}. The monolayer, about 4.06~\AA{} thick, is a distorted Bi-Pt-Bi sandwich in which each Pt atom is covalently bonded to Bi atoms above and below it [Fig.~\ref{struc}(c)].

The monolayer has lower symmetry than the bulk. The Bi atoms of one outer layer are vertically displaced relative to those of the other, which removes both inversion $\mathcal{P}$ and the horizontal mirror $M_z$, resulting in an out-of-plane polarization. Reversing the sense of the Bi displacement gives a second, energetically equivalent structure of opposite polarization. We label the two states U and D as shown in Fig.~\ref{struc}(a) and (b). They are related by inversion and connected through a centrosymmetric, nonpolar intermediate structure~\cite{yang2024twodimensional}.

\subsection{Electronic structure and Berry curvature dipole}

All monolayer results below refer to the D-polarized structure [Fig.~\ref{struc}(b)], in which the Bi atoms of the top layer are buckled while those of the bottom layer are coplanar. We begin by identifying which BCD components symmetry allows. Since the BCD is a pseudotensor, a point-group operation represented by the matrix $S$ imposes the condition~\cite{sodemann2015quantum}
\begin{equation}
D = \det(S) \, S D S^{-1}.
\label{eq:bcd_symmetry}
\end{equation}
The pristine monolayer is invariant under $C_{3z}^{\pm}$ and the mirrors $M_y$, $M[1\,\bar{1}\,0]$, and $M[210]$. Applying Eq.~\eqref{eq:bcd_symmetry} to these operations, the threefold rotation alone already requires $D_{xz} = D_{yz} = 0$. A uniaxial strain along $x$ or $y$ removes the rotation and the two oblique mirrors but preserves $M_y$. Under $M_y$, $\Omega_z$ and $k_y$ both change sign while $k_x$ does not, so $D_{xz}$ is odd and must vanish, whereas $D_{yz}$ is even and is allowed. The uniaxially strained monolayer therefore has exactly one nonzero allowed BCD component, $D_{yz}$.

\begin{figure}[!t]
\centering
\includegraphics[width=\columnwidth,height=0.3\textheight,keepaspectratio]{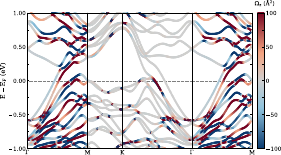}
\caption{Electronic band structure of DD-stacked bilayer PtBi$_2$, showing a prominent Rashba splitting at the $\Gamma$ point. The color scale on the bands indicates the Berry curvature values.}
\label{bi-bs}
\end{figure}

Figure~\ref{mono-bs} shows the band structure of the unstrained monolayer, which is metallic. A large Rashba splitting~\cite{PismaZhETF.39.66} is visible around $\Gamma$, arising from the strong spin-orbit coupling of Bi together with the lack of inversion symmetry in the polar structure.

We applied uniaxial strains of 0.2-1.0\% along $x$ and $y$, both tensile and compressive, restricting ourselves to small values that are experimentally accessible. Over this range the band dispersion and the Rashba splitting change very little. Despite of these small changes, the Berry curvature carried by the bands is tuned substantially. As Fig.~\ref{mono-bs} shows, the curvature is concentrated at band crossings and near-degeneracies and is small elsewhere, as expected from the energy denominator in Eq.~\eqref{eq:omega}. Strain redistributes and rescales these concentrations, which produces a BCD, as we will see.

Figure~\ref{mono-uni} confirms that strain activates $D_{yz}$ in all four cases. The BCD peaks lie between $-0.1$ and $0$~eV, just below the Fermi level, which is the energy window in which Fig.~\ref{mono-bs} shows dense band crossings and the Rashba-split bands. Tensile strain along $x$ [Fig.~\ref{mono-uni}(b)] gives a systematic trend with the peak being largest at 0.2\% and decreasing steadily as the strain increases. The other three cases [Fig.~\ref{mono-uni}(a), (c), and (d)] show no comparably clear dependence on the magnitude of the strain applied. Nevertheless, across all four cases, the largest peaks are of the order of $10^{-1}$~\AA.

We also compared the two polarization states. Figures~\ref{u-d}(a) and (b) show $D_{yz}$ for the U and D structures under 0.2\% strain along $x$ and $y$. The two curves have nearly equal magnitude and opposite sign. Since U and D are related by inversion, under which the BCD changes sign while a uniaxial strain is unchanged, symmetry requires $D_{yz}^{\mathrm{U}} = -D_{yz}^{\mathrm{D}}$ exactly. We attribute the small residual differences to the finite accuracy of the Wannier interpolation. This sign reversal provides a second handle on the nonlinear Hall response that is independent of strain. Strain controls whether a BCD exists and how large it is, whereas the polarization fixes its sign. Since the U and D states are degenerate and separated by a finite energy barrier, the chosen sign is retained without any applied field. This is in contrast with BCD induced by an out-of-plane gate field, which persist only as long as the field is applied~\cite{zhang2018electrically,bandyopadhyay2022electrically,mondal2026electric}. At fixed strain and fixed measurement geometry, reversing the polarization would therefore reverse the direction of both the rectified and the second-harmonic Hall currents. The polarization state could thus be written and later read out electrically and non-destructively through the sign of the nonlinear Hall voltage~\cite{xiao2020electrical}. This could be a useful nonlinear probe for polar metals.

\begin{figure*}[t]
\centering
\includegraphics[width=0.95\textwidth,height=0.45\textheight,keepaspectratio]{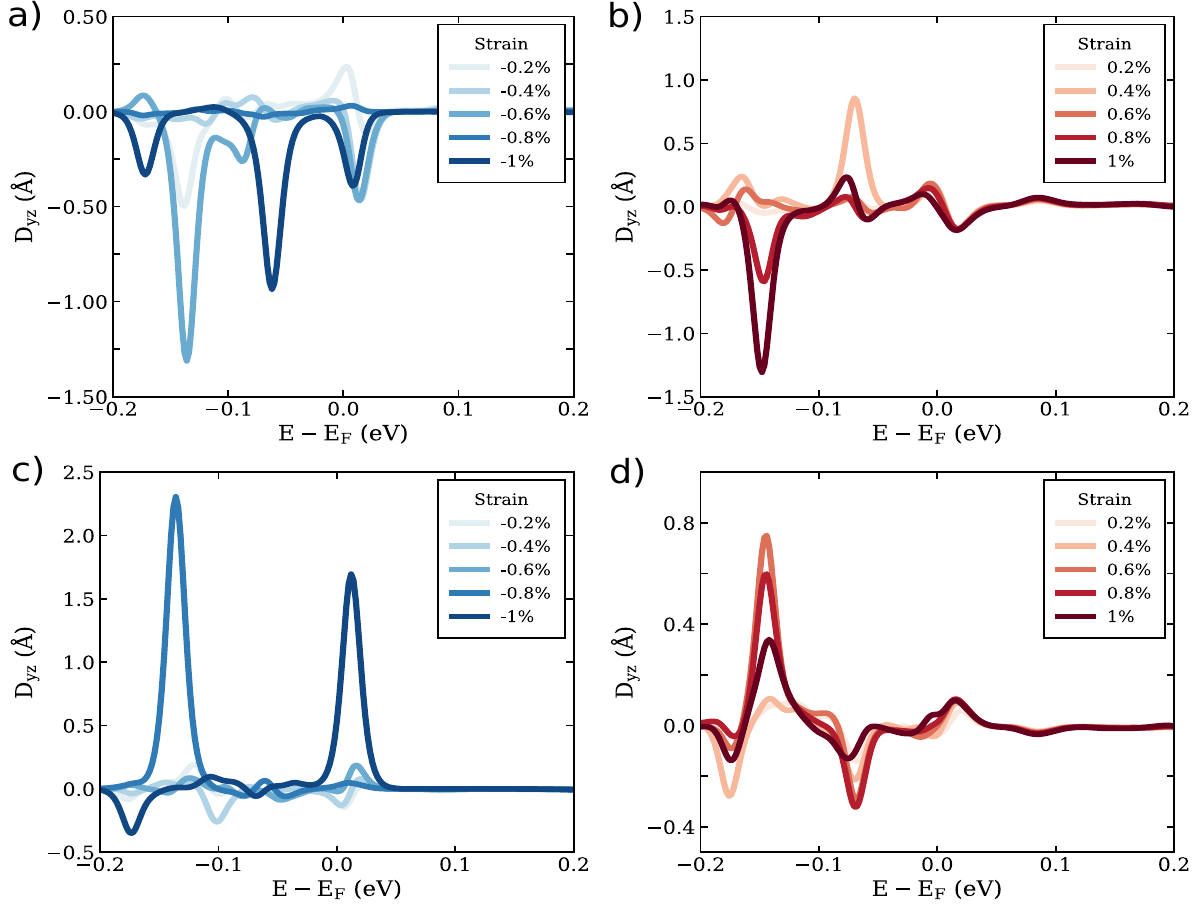}
\caption{Variation of the BCD with uniaxial strain in bilayer PtBi$_2$ with (a) compressive and (b) tensile strain along the $x$-axis and (c) compressive and (d) tensile strain along the $y$-axis. The BCD peaks lie below the Fermi level and have magnitudes of order 1~\AA, which are higher than the monolayer case.}
\label{bi-uni}
\end{figure*}

\section{B\lowercase{ilayer} P\lowercase{t}B{\lowercase{i}}\textsubscript{2}}

\subsection{General properties}

A PtBi$_2$ bilayer consists of two of the polar monolayers described above, bound by van der Waals forces, with an in-plane lattice constant ($\approx 6.56$~\AA) essentially equal to that of the monolayer~\cite{pan2026multistate}. Since each layer can be polarized either U or D, four bilayer stacking arrangements are possible, namely, UU, DD, UD, and DU. In the parallel stackings, UU and DD, the polarizations add, and the bilayer retains $C_{3v}$ symmetry and a net out-of-plane polarization. In the antiparallel stackings, UD and DU, the polarizations cancel and these two structures are related to each other by inversion and are centrosymmetric with a $C_{2h}$ symmetry~\cite{pan2026multistate}.

Total energy calculations find the parallel UU/DD stacking to be the ground state, with the antiparallel UD/DU stacking metastable~\cite{pan2026multistate}. All four stacking arrangements are metallic. In UU and DD configurations, the absence of inversion symmetry allows a sizable Rashba splitting near $\Gamma$, and the two stackings have spin-dependent responses of opposite sign. In UD and DU arrangements, inversion symmetry keeps the bands spin-degenerate~\cite{pan2026multistate}. Here we focus on the energetically favored, polar UU/DD stacking and ask how its additional bands and Rashba-split states affect the strain-induced BCD.

\subsection{Electronic structure and Berry curvature dipole}

\begin{figure*}[t]
\centering
\includegraphics[width=0.95\textwidth,height=0.45\textheight,keepaspectratio]{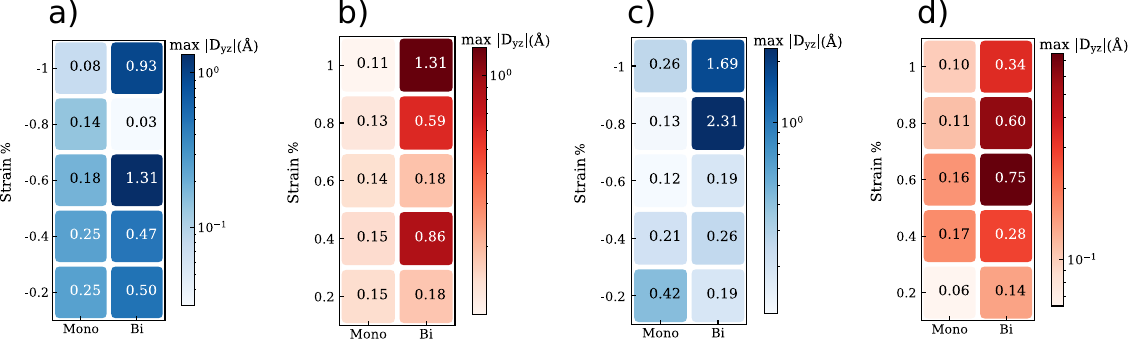}
\caption{Peak magnitude of the Berry curvature dipole as a function of uniaxial strain and layer number with (a) and (b) strain along the $x$-axis and (c) and (d) strain along the $y$-axis. The numbers in the boxes are the maximum values of $|D_{yz}|$ within the energy window from $-0.2$ to $0.2$~eV, for the monolayer (Mono) and the bilayer (Bi).}
\label{max}
\end{figure*}

We restrict our attention to the UU/DD stacking for two reasons. First, the UD and DU stackings are centrosymmetric, so their BCD vanishes identically. Second, in UD/DU inversion symmetry keeps every band spin-degenerate, whereas in UU/DD the Rashba splitting lifts this degeneracy and produces many more distinct bands and crossings near the Fermi level. Since UU and DD are related by inversion, they have identical band structures, and we performed the band structure and strain-dependent calculations (Figs.~\ref{bi-bs}, \ref{bi-uni}, and \ref{max}) for the DD arrangement. The UU stacking was additionally computed under 0.2\% strain for the direct comparison of the two polarization states shown in Fig.~\ref{u-d}(c) and (d).

The band structure of the unstrained DD bilayer is shown in Fig.~\ref{bi-bs}. It retains the Rashba splitting at $\Gamma$ seen in the monolayer, but the second layer roughly doubles the number of bands in the same energy window and with it the number of crossings that can act as Berry curvature hot spots. As in the monolayer, strain leaves the dispersion largely unchanged and mainly modifies the Berry curvature near these crossings.

The DD bilayer has the same point group operations as the monolayer, so the symmetry analysis of the previous section carries over unchanged. As before, the BCD vanishes in the pristine bilayer, and uniaxial strain along $x$ or $y$ activates only the $D_{yz}$ component. We applied uniaxial strain as for the monolayer and our results are shown in Fig.~\ref{bi-uni}. The monotonic trend found for tensile strain along $x$ in the monolayer is not present in the bilayer, although a weak systematic dependence may be discernible under tensile strain along both axes. The BCD peaks now spread over a wider window, from $0$ to $-0.2$~eV below the Fermi level, consistent with the larger number of band crossings and Rashba-split states in this range. Most importantly, the peak magnitudes reach the order of 1~\AA, several times larger than in the monolayer, as summarized in Fig.~\ref{max}.

Figure~\ref{max} collects the largest value of $|D_{yz}|$ within $-0.2$ to $0.2$~eV energy window for every strain configuration in both thicknesses. We find three notable features. First, the enhancement in the bilayer is systematic and is not restricted to a few favorable strains. The bilayer exceeds the monolayer in nearly all (18 of the 20) configurations, the only exceptions being $-0.8\%$ strain along $x$ (0.14~\AA{} versus 0.03~\AA) and $-0.2\%$ strain along $y$ (0.42~\AA{} versus 0.19~\AA). Averaged over all twenty configurations, the peak BCD rises from about 0.17~\AA{} in the monolayer to about 0.66~\AA{} in the bilayer, an increase by a factor of about four. In individual cases the ratio is much larger, for example 2.31~\AA{} versus 0.13~\AA{} ($\approx 18$) at $-0.8\%$ strain along $y$ and 1.31~\AA{} versus 0.11~\AA{} ($\approx 12$) at 1\% tensile strain along $x$.

\begin{figure*}[t]
\centering
\includegraphics[width=0.95\textwidth,height=0.45\textheight,keepaspectratio]{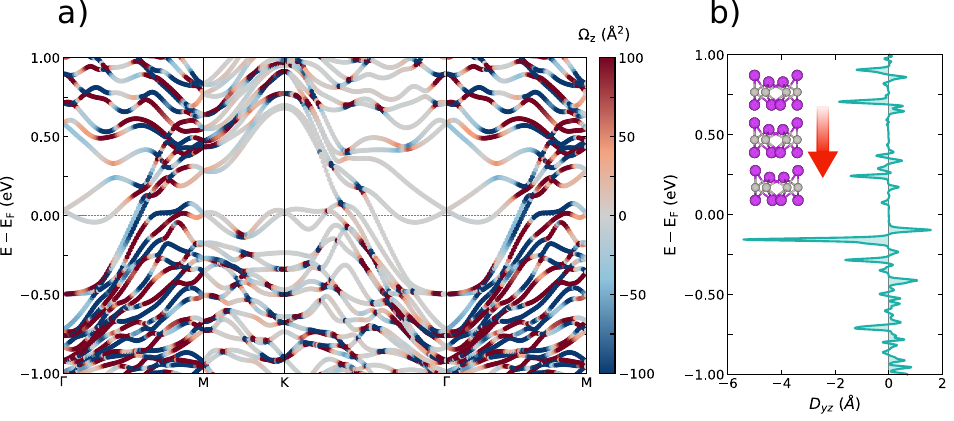}
\caption{(a) Electronic band structure of DDD-stacked trilayer PtBi$_2$, showing a prominent Rashba splitting at the $\Gamma$ point. The color scale on the bands indicates the Berry curvature. (b) BCD component $D_{yz}$ as a function of energy under 0.2\% uniaxial strain along the $x$-axis.}
\label{bs-tri}
\end{figure*}

Second, we observe that the two thicknesses respond to strain in qualitatively different ways. In the monolayer, the peak values remain within a narrow range, from 0.06 to 0.42~\AA, and vary smoothly. For tensile strain along $x$ they decrease monotonically from 0.15 to 0.11~\AA{} [Fig.~\ref{max}(b)]. In the bilayer, the peak values span almost two orders of magnitude, from 0.03 to 2.31~\AA, and vary non-monotonically. Under compressive strain along $y$, for instance, we find that the peak jumps from 0.19~\AA{} at $-0.6\%$ to 2.31~\AA{} at $-0.8\%$ [Fig.~\ref{max}(c)]. This sensitivity is consistent with the band structure in Fig.~\ref{bi-bs}. With many closely spaced Rashba-split bands near the Fermi level, a small strain can bring a pair of bands into near-degeneracy within the energy window. This, in turn, can create Berry curvature hot spots that dominate the BCD through the energy denominator of Eq.~\eqref{eq:omega}. The sharp, isolated peaks in Figs.~\ref{bi-uni}(a) and (c) arise from such a mechanism.

Third, we find that the largest bilayer responses arise for compressive strain, in particular along $y$. In these cases the peak reaches 1.69~\AA{} at $-1\%$ and 2.31~\AA{} at $-0.8\%$, whereas tensile strain along $y$ yields at most 0.75~\AA{} [Fig.~\ref{max}(d)]. Taken together, our results show that the bilayer is more strongly responding and it is the more strain-sensitive system. A strain of a fraction of a percent can change $D_{yz}$ by an order of magnitude, which makes the bilayer attractive for strain-tunable nonlinear Hall devices.

The comparison between the UU and DD bilayers in Figs.~\ref{u-d}(c) and (d) mirrors the monolayer result. Under the chosen 0.2\% strain, the two stackings give BCD values of nearly equal magnitude and opposite sign, as required by their inversion relation. The bilayer BCD has several peaks of both signs within the energy window, originating from different groups of bands, nevertheless, the entire energy profile is reversed between UU and DD. A strained bilayer thus supports two distinguishable nonlinear Hall states: a signal of one sign for DD and the opposite sign for UU. The NLHE could therefore serve as an all-electrical probe of the multistate polarization configurations proposed for PtBi$_2$ bilayers~\cite{pan2026multistate}, complementary to the spin-charge conversion discussed there.

\section{T\lowercase{rilayer} P\lowercase{t}B{\lowercase{i}}\textsubscript{2}}

To test whether the enhancement of BCD continues beyond the bilayer, we carried out calculations for the trilayer. With three layers, each polarized U or D, many stacking sequences are possible. Note that sequences related by inversion, such as UUU and DDD, have identical band structures. A full survey of these stackings is beyond the scope of the present work, and we consider only the fully parallel DDD stacking under 0.2\% uniaxial strain along $x$.

The trilayer band structure in Fig.~\ref{bs-tri}(a) shows the same Rashba splitting at $\Gamma$ as the thinner structures. The number of bands near the Fermi level increases further, continuing the trend from Fig.~\ref{mono-bs} to Fig.~\ref{bi-bs}. In addition, a large Rashba splitting now appears nearly at the Fermi level itself, which is absent in the monolayer and the bilayer. The corresponding BCD, as presented in Fig.~\ref{bs-tri}(b), is finite with its largest peak located close to the Fermi level. This peak exceeds 5~\AA, more than twice the largest value found for any strained monolayer or bilayer configuration [2.31~\AA, Fig.~\ref{max}(c)]. Although limited to a single stacking and strain, this result indicates that the BCD continues to grow from the bilayer to the trilayer. A systematic study of thicker films and other stacking configurations would be a natural extension of this work. Although we have computed the BCD only the DDD stacking, the behavior under polarization reversal follows directly from symmetry. The fully reversed UUU stacking is the inversion image of DDD, a uniaxial strain along $x$ or $y$ is invariant under inversion, and the BCD is odd under inversion. Hence $D_{yz}^{\mathrm{UUU}} = -D_{yz}^{\mathrm{DDD}}$ exactly, as in the monolayer and bilayer, and we expect the UUU trilayer to show an equally large peak of more than 5~\AA{} with an opposite sign.

\section{Nonlinear Hall response of strained P\lowercase{t}B\lowercase{i}\textsubscript{2}}
 
We now relate our computed BCD to the signal that a transport measurement would detect. In a typical experiment, an ac current at frequency $\omega$ is passed through the sample, and the transverse voltage is recorded at $2\omega$ and at zero frequency. For a driving field $\vec{\mathcal{E}}(t) = \text{Re}[\vec{\mathcal{E}}_{0}e^{i\omega t}]$, the BCD gives rise to a rectified current $j^{(0)}_{a} = \chi_{abc}\mathcal{E}^{*}_{b}\mathcal{E}_{c}$ and a second-harmonic current $j^{(2\omega)}_{a} = \chi_{abc}\mathcal{E}_{b}\mathcal{E}_{c}$, with all indices running over $x$ and $y$. In two dimensions, where only $\Omega_z$ is finite, the nonlinear conductivity is fixed entirely by the components $D_{bz}$, as defined in Eq.~\eqref{eq:bcd}, yielding~\cite{sodemann2015quantum}
\begin{equation}
\chi_{abc} = -\epsilon_{azc}\, \frac{e^3 \tau}{2\hbar^2(1 + i\omega\tau)}\, D_{bz},
\label{eq:chi}
\end{equation}
where $\epsilon_{azc}$ is the Levi-Civita symbol and $\tau$ is the relaxation time. Equivalently, the second-harmonic current can be written in vector form as
\begin{equation}
\vec{j}^{(2\omega)} = \frac{e^3 \tau}{2\hbar^2(1 + i\omega\tau)}\, \hat{z} \times \vec{\mathcal{E}}\, (\vec{D} \cdot \vec{\mathcal{E}}), \qquad \vec{D} = (D_{xz}, D_{yz}).
\label{eq:j2w}
\end{equation}

For strained PtBi$_2$, the mirror $M_y$ forces $D_{xz} = 0$, so that $\vec{D}$ points along $y$. Writing the in-plane field as $\vec{\mathcal{E}} = \mathcal{E}(\cos\theta, \sin\theta)$, with $\theta$ measured from the $x$-axis, Eq.~\eqref{eq:j2w} gives a transverse current of magnitude
\begin{equation}
j_{\perp}^{(2\omega)} = |\chi_{xyy}|\, \mathcal{E}^2\, |\sin\theta|, \qquad \chi_{xyy} = \frac{e^3 \tau}{2\hbar^2(1 + i\omega\tau)}\, D_{yz}.
\label{eq:angle}
\end{equation}
This expression yields three experimental signatures. First, the signal grows quadratically with the driving field. Second, it depends on the field direction such that it vanishes for a field along $x$ and is largest for a field along $y$, where it reduces to $j_x^{(2\omega)} = \chi_{xyy}\mathcal{E}_y^2$, so measurements in a multi-terminal geometry can distinguish it from other second-order effects. Third, because $D_{yz}$ changes sign between the U and D states (Fig.~\ref{u-d}), reversing the polarization reverses the sign of the transverse signal at fixed field direction.
 
To estimate magnitudes, we take the low-frequency limit $\omega\tau \ll 1$, in which $\chi_{xyy} \simeq e^3\tau D_{yz}/2\hbar^2$, and a relaxation time $\tau = 1$~ps. For the largest bilayer value, $D_{yz} = 2.31$~\AA{} [Fig.~\ref{max}(c)], this gives
\begin{equation}
\chi_{xyy} \approx 4.27\times10^{-11}\ {\rm A\,m/V^2},
\end{equation}
corresponding to a second-harmonic sheet current density
\begin{equation}
j_x^{(2\omega)} \approx 4.27\times10^{-7}\ {\rm A/m}
\end{equation}
for a field $\mathcal{E}_y = 100$~V/m. The trilayer peak of more than 5~\AA{} would raise these values to $\chi_{xyy} \gtrsim 9.2\times10^{-11}$~A\,m/V$^2$ and $j_x^{(2\omega)} \gtrsim 9.2\times10^{-7}$~A/m under the same conditions.
 
These figures are intended only as order-of-magnitude guides for this material class. Neither $\tau$ nor the field strength has been measured for PtBi$_2$ and the values used here are representative of the conditions in reported nonlinear Hall experiments on two-dimensional and layered materials~\cite{ma2019observation,kang2019nonlinear,kumar2021room}. 

\section{Summary and Outlook}

In summary, we have combined first-principles calculations with Wannier-based tight-binding models to study the BCD-induced NLHE in few-layer PtBi$_2$, a promising two-dimensional polar metal. Our symmetry analysis showed that the threefold rotation axis of both the monolayer and the DD/UU-stacked bilayer forces the BCD to vanish in the unstrained crystal. A uniaxial strain along $x$ or $y$ removes this axis while preserving the mirror $M_y$, which leaves $D_{yz}$ as the only nonzero component. We computed that the peak magnitude of $D_{yz}$ is of order $10^{-1}$~\AA{} in the monolayer, reaches order 1~\AA{} in the bilayer, and exceeds 5~\AA{} in the DDD-stacked trilayer under reasonable strain values. We traced this enhancement to the larger number of bands and Berry curvature hot spots that each additional layer introduces. In both the monolayer and the bilayer, we found that the BCD reversed its sign between the two polarization states, consistent with their inversion relation. The same inversion argument requires the trilayer BCD to reverse sign between the DDD and UUU stackings, so polarization control of the sign extends to the trilayer as well.

Our results identify few-layer PtBi$_2$ as a platform in which the nonlinear Hall response can be controlled continuously through strain and, should the polarization prove switchable, discretely through polarization reversal. This is a combination that conventional nonpolar strain-engineered nonlinear Hall materials do not exhibit. Several extensions also follow naturally from our proposal. A systematic study of trilayer and thicker films, including the different stacking sequences, could be a fruitful extension of the current work. Experimentally, second-harmonic transport or optical measurements on exfoliated PtBi$_2$ flakes under controlled uniaxial strain could test our predictions directly.

\section*{Acknowledgments}

We thank A. Reja, N.B. Joseph, N. Devaraj, and A. Bose for useful discussions. A.M. thanks Indian Institute of Science for a fellowship. A.N. acknowledges DST CRG grant (CRG/2023/000114) for support.

\bibliography{ref}

\end{document}